\documentclass[%
 aip,
 amsmath,amssymb,
preprint,%
reprint,%
]{revtex4-2}

\usepackage{graphicx, caption}% Include figure files
\usepackage{dcolumn}% Align table columns on decimal point
\usepackage{bm}% bold math
\usepackage[utf8]{inputenc}
\usepackage[T1]{fontenc}
\usepackage{mathptmx}

\usepackage{dcolumn}% Align table columns on decimal point
\usepackage{bm}% bold math
\usepackage[utf8]{inputenc}
\usepackage[T1]{fontenc}

\usepackage{threeparttable }
\usepackage{amsmath}

\usepackage{enumitem,kantlipsum}
\usepackage{etoolbox}
\usepackage[version=4]{mhchem}
\usepackage{xcolor}
\usepackage{appendix}
\usepackage{adjustbox}

\usepackage[figuresright]{rotating}
\usepackage{graphicx}
\usepackage{subcaption}

\usepackage{cleveref}
\Crefname{equation}{Eq.}{Eqs.}

\makeatletter
\def\@email#1#2{%
 \endgroup
 \patchcmd{\titleblock@produce}
  {\frontmatter@RRAPformat}
  {\frontmatter@RRAPformat{\produce@RRAP{*#1\href{mailto:#2}{#2}}}\frontmatter@RRAPformat}
  {}{}
}%
\makeatother

\begin{document}

\preprint{AIP/123-QED}

\title{Linear response theory for open-shell systems with multiconfigurational short-range density functional theory}

\author{Frederik Kamper Jørgensen}
\affiliation{Department of Physics, Chemistry and Pharmacy, University of Southern Denmark, Campusvej~55, DK--5230 Odense M, Denmark}

\author{Hans Jørgen Aagaard Jensen}
\affiliation{Department of Physics, Chemistry and Pharmacy, University of Southern Denmark, Campusvej~55, DK--5230 Odense M, Denmark}

\author{Erik Donovan Hedegård}
\affiliation{Department of Physics, Chemistry and Pharmacy, University of Southern Denmark, Campusvej~55, DK--5230 Odense M, Denmark}
\email{erdh@sdu.dk}

\date{\today}

\begin{abstract}
\subsection*{Abstract}\noindent
This paper presents the derivation and implementation of singlet linear response for open-shell reference wave functions within the hybrid multiconfigurational short-range density functional theory (MC-srDFT) model. This new development allows for determining singlet response properties for systems that are often challenging for methods utilizing single-determinant wave function parameterizations. We demonstrate how MC-srDFT can obtain the correct UV-vis spectra for a seemingly simple hexaaqua nickel(II) ion, \ce{[Ni(H2O)6]^{2+}}. In regular KS-DFT, however, the obtained spectrum is qualitatively wrong, which is corrected by the MC-srDFT method. 

\end{abstract}

\keywords{}%Use showkeys class option if keyword

\maketitle

\section{INTRODUCTION}

Kohn-Sham density functional theory (KS-DFT) is the most widely applied methods in computational quantum chemistry. 
A large part of its success can be ascribed to its efficient and relatively accurate handling of dynamical correlation.\cite{burke2005,burke2012,jones2015,tealeDFTExchange2022}
With the extension of KS-DFT to linear response theory, it also became possible to describe electronic excitations and thus UV-vis and X-ray absorption spectra.
The most common formulation of linear response theory is also known as time-dependent density functional theory (TD-DFT).\cite{casida2012,salek2002density}

Despite the great success of KS-DFT and TD-DFT in various areas of chemistry, there remain areas where they fall short.
One of these areas is strongly correlated systems.
While these systems can be found in all areas of chemistry, transition metal complexes are particularly famous for displaying strong correlation.\cite{khedkar2021,jorgensen2024}
However, transition metals are also a critical part of novel materials, and catalysts often play important roles in biological processes, such as enzymatic function and activity.
Theoretical methods that can handle strong correlations are critical to understanding these systems.
In transition metals, the strong correlation typically occurs due to the partial occupation of the $d$--orbitals, resulting in near-degeneracies and multiple possible ground-state spin states.
In fact, high-valent transition metals can also exhibit strong correlation, even with an empty $d$--shell.\cite{olsen2017}
Another issue particularly relevant to TD-DFT is that excitations within the $d$--shell often also gives rise to excitations with a high character of double excitation, which are not included in standard TD-DFT.
The consequence of which is the calculation of UV-vis spectra which become qualitatively wrong.\cite{vlahovi2015}

To effectively model transition metal complexes, multi-configurational methods capable of encapsulating these near-degeneracies within the \emph{d}--orbitals have been developed, typically of the complete active space (CAS) variant.\cite{khedkar2021,jorgensen2024,neese2007}
In these methods, the wave function is expanded as a full configuration interaction, i.e., all possible Slater determinants, within a given active space of orbitals and electrons.
These methods also incorporate double excitations within the selected CAS space by default.
Although CAS wave functions with very large active spaces can be accurate\cite{jorgensen2024}, this usually becomes computationally intractable.
Instead, the CAS wave function is usually corrected with second-order perturbation theory as CASPT2 and NEVPT2\cite{andersson1990,andersson1992,angeli2001}, which mainly account for dynamical correlation not included within the CAS space.
However, even such perturbative corrections often make the calculations prohibitively expensive.

Because of these problems, a different strategy to describe strong correlation has emerged: a multi-configurational wave function is used with so-called active orbitals expected to give rise to strong correlation, whereas a tailored KS-DFT functional is used to include dynamical correlation.
Different formulations of these methods exist, since different strategies have been developed to avoid double-counting of electron-electron interactions when combining a CAS wave function with a KS-DFT type of functional.\cite{hedegaard2020}
Some methods use KS-DFT as an energy-correction, which has most recently been associated with the use of on-top pair densities\cite{becke1995extension,perdew1995escaping,sharma2021,hapka2020}.
More recently, on-top pair density methods have also been formulated variationally with the use of Lagrange multipliers\cite{scott2024,rodrigues2023}.

A different family of methods employs a \emph{range-separation} of the two-electron repulsion operator.\cite{savin1995}
At short ranges, the electron correlation is primarily assignable to dynamic correlation for which KS-DFT like functionals are utilized in order to efficiently capture this effect (while limiting the self-interaction error of KS-DFT, due to the faulty asymptotic behavior of the usual KS-DFT xc functional at long range).
Another advantage of this method -- denoted multiconfigurational short-range DFT (MC-srDFT) is that short-range functionals have been tailored\cite{toulouse2004} to ensure that the method is constructed variationally while double-counting of electron-electron interactions is strictly avoided.
Thereby, the methods can be straightforwardly extended to linear response theory\cite{fromager2013multi,Hubert2016a,Hubert2016b,kjellgren2019triplet,kjellgren2021,jorgensen2022multiconfigurational}. 
This enables us to exploit another advantage of the MC-srDFT, namely that the TD--MC-srDFT (or linear response) formulation can describe double excitations through the configuration interaction parts.\cite{fromager2013multi,hedegaard2015} 

Until now, the MC-srDFT method has only been formulated for open-shell systems within a state-specific optimization protocol.\cite{hedegaard2018multiconfigurational}
Thus, all the advantages of linear response theory, for example when more than the first few excited states are relevant, cannot be exploited.
This is rather limiting for transition metals, where open shells with many low-energy states are often encountered.
In this work, we derive and implement the (singlet) linear response equations for an open-shell reference wave function. 
Although we have recently combined a long-range multi-configurational wave function and on-top pair functionals\cite{jorgensen2025} in a variational method, we here focus exclusively on spin-dependent functionals.
We showcase the new capabilities of the model by determining low-lying excitation energies of an open-shell $3d$ transition metal that is known to contain double-excitation character.
We show that regular TD-DFT cannot describe the first three multiplets (e.g., the first nine states) correctly, but this is corrected by the TD-MC-srDFT method. 

The article is structured as follows; Section \ref{Theory} briefly introduces the main ideas and equations of the MC-srDFT hybrid model.
A more elaborate derivations of the necessary equations for an open-shell variational wave function optimization of the MC-srDFT model and discussion hereof can be found in Ref. \citenum{hedegaard2018multiconfigurational}.
Next we proceed by introducing the most important equations for a linear response treatment of excited states with emphasis on open-shell systems in Section \ref{QUASI-ENERGY}.
After an overview of the developed theory, 
we present computational details and results in Section \ref{Comp} and Section \ref{Results}.
Finally, we conclude in Section \ref{Conclusion}.

\section{THEORETICAL BACKGROUND}\label{Theory}
\subsection{Multiconfigurational short-range density functional theory}\label{MCsrDFT}
In the MC-srDFT hybrid model the traditional electron-electron repulsion operator, $r_{ij}^{-1}=|\textbf{r}_i-\textbf{r}_j|^{-1}$, is separated into a long-range and a short-range operator by use of the error-function
\begin{align}
    \hat{g}\left(\textbf{r}_i,\textbf{r}_j\right)&=\hat{g}^{\mathrm{lr},\mu}\left(\textbf{r}_i,\textbf{r}_j\right)+\hat{g}^{\mathrm{sr},\mu}\left(\textbf{r}_i,\textbf{r}_j\right) \nonumber \\
    &= \frac{\text{erf}(\mu r_{ij})}{r_{ij}}+{\frac{1-\text{erf}(\mu r_{ij})}{r_{ij}}}
    \label{range-separation-operator}
\end{align} 
where the first term describes the long-range (lr) and the second term the short-range (sr) electron–electron interaction.
The extent of the range-separation is controlled through the range-separation parameter $\mu$.
Earlier studies have found an optimal value of $\mu=0.4$ a.u.$^{-1}$ for organic molecules\cite{fromager2007universality}, whilst a larger $\mu$ of $1.0$ a.u.$^{-1}$ for transition metals is preferable\cite{kjellgren2019triplet}.
An important consequence of the separation in Eq.~\eqref{range-separation-operator} is that it allows MC-srDFT hybrids to be constructed without double counting of electron correlation.
The avoidance can be realized by considering the form of the lr-Hamiltonian which solely incorporates the long-range correlation of the wave function whereas the short-range interactions are handled through short-range density functionals.
The lr-Hamiltonian is defined as
\begin{align}\label{srdft_hamiltonian}
    \hat{H}^{\mathrm{lr},\mu}=\sum_{pq}h_{pq}\hat{E}_{pq}+\frac{1}{2}\sum_{pq,rs}g^{\mathrm{lr},\mu}_{pq,rs}\hat{e}_{pq,rs},
\end{align}
where $h_{pq}$, and $g_{pq,rs}^{\mathrm{lr},\mu}$ contain the one-electron integrals and the long-range  two-electron integrals, respectively.
The operators $\hat{E}_{pq}$ and $\hat{e}_{pq,rs}$ are the one- and two-electron singlet excitation operators,
\begin{subequations}
\begin{align}
    \hat{E}_{pq} &= a^\dagger_{p\alpha}a_{q\alpha}+a^\dagger_{p\beta}a_{q\beta}\\
    \hat{e}_{pq,rs} &= \hat{E}_{pq}\hat{E}_{rs}-\delta_{qr}\hat{E}_{ps}.
\end{align}
\end{subequations}
As a consequence of the separation of the inter-electronic interaction, Eq. \eqref{range-separation-operator}, the total energy expression becomes separable into long-range and short-range contribution.
In the MC-srDFT model, the long-range contribution is determined as an ordinary expectation value as in regular MCSCF, whilst the short-range contributions are formulated in terms of a Hartree (H) and an exchange--correlation (xc) density functional, each dependent on the electron density constructed from the long-range wave function.
This reformulation allows the long-range static correlation to be handled efficiently through the CI wave function while the short-range dynamic correlation is efficiently captured by the xc-functional.
The total MC-srDFT energy can thus be written as
\begin{align}\label{srdft_energy}
    E\left(\boldsymbol{\lambda}\right)&=\langle\Psi^\mu(\boldsymbol{\lambda})|\hat{H}^{\mathrm{lr},\mu}|\Psi^\mu(\boldsymbol{\lambda})\rangle\nonumber\\
    &+E^{\mathrm{sr},\mu}_{\mathrm{H}}\left[\rho_\mathrm{C}(\textbf{r},\boldsymbol{\lambda})\right]+E^{\mathrm{sr},\mu}_{\mathrm{xc}}\left[\xi(\textbf{r},\boldsymbol{\lambda})\right] \nonumber \\
    &=E^{\mathrm{lr},\mu}(\boldsymbol{\lambda})+E^{\mathrm{sr},\mu}_{\mathrm{H}}\left[\rho_\mathrm{C}(\textbf{r},\boldsymbol{\lambda})\right]+E^{\mathrm{sr},\mu}_{\mathrm{xc}}\left[\xi(\textbf{r},\boldsymbol{\lambda})\right]
\end{align}
where the long-range MC wave function $\Psi^\mu$ is fully described by the non-redundant wave function parameters collectively represented as $\boldsymbol{\lambda}^\top=\left(\boldsymbol{c}^\top,\,\boldsymbol{\kappa}^\top\right)$, with $\boldsymbol{c}$ and $\boldsymbol{\kappa}$ being the configuration coefficients and the orbital rotation parameters, respectively.
In the abstract notation within Eq. \eqref{srdft_energy}, $\xi$ symbolizes the parameters of the approximate short-range xc-kernel, the precise mathematical form and variables of which depend  on the class of functional used.
In this work, we consider two classes of short-range xc-functionals; the local density approximation (srLDA) and the generalized gradient approximation (srGGA).
As a result, the short-range energy density $e^\mathrm{sr}_\mathrm{xc}\left(\xi\right)$ will depend on both the local electron density and electronic gradients hereof.
We define the relevant two densities and three density gradients represented by $\xi$ as
\begin{subequations}
\begin{align}
    \rho_X(\textbf{r},\boldsymbol{\lambda}) &= \sum_{pq}\Omega_{pq}(\textbf{r})\;\langle\Psi(\boldsymbol{\lambda})|\hat{O}^X_{pq}|\Psi(\boldsymbol{\lambda})\rangle
    \nonumber\\
    &= \sum_{pq}\Omega_{pq}(\textbf{r})\;D^X_{pq}(\boldsymbol{\lambda})
    \\
    \gamma_{XY}(\textbf{r},\boldsymbol{\lambda}) &= \nabla\rho_X(\textbf{r},\boldsymbol{\lambda})\cdot\nabla\rho_Y(\textbf{r},\boldsymbol{\lambda})
\end{align}
\end{subequations}
with $X,Y\in\{\mathrm{C},\mathrm{S}\}$ representing a charge or a spin density, solely dependent on the nature of the operator $\hat{O}^X_{pq}$ defining the density matrix elements $D^X_{pq}(\boldsymbol{\lambda})$.
The singlet and triplet operators are defined as,
\begin{subequations}
\begin{align}\label{Ox_operator}
    \hat{O}_{pq}^{C} &=
    \hat{E}_{pq} = a^\dagger_{p\alpha} a_{q\alpha} + a^\dagger_{p\beta} a_{q\beta} &  \text{singlet perturbation,}\\
    \hat{O}_{pq}^{S} &=
    \hat{T}_{pq} = a^\dagger_{p\alpha} a_{q\alpha} - a^\dagger_{p\beta} a_{q\beta} & \text{triplet perturbation.}
\end{align}
\end{subequations}

The computational expression for the short-range Hartree and xc functional contributions to the energy are\cite{hedegaard2018multiconfigurational}
\begin{subequations}
\begin{align}
    E^{\mathrm{sr},\mu}_\mathrm{H}\left[\rho_\mathrm{C}(\textbf{r},\boldsymbol{\lambda})\right] &= \frac{1}{2}\sum_{pq,rs}D_{pq}^\mathrm{C}\;g^{\mathrm{sr},\mu}_{pq,rs}\;D_{rs}^\mathrm{C}=\frac{1}{2}\sum_{pq}D_{pq}^\mathrm{C}\;j_{pq}^\mathrm{sr} \label{Hartree}\\ E^{\mathrm{sr},\mu}_\mathrm{xc}\left[\xi(\textbf{r},\boldsymbol{\lambda})\right] &=\int e^\mathrm{sr}_\mathrm{xc}\left(\xi\right)\,\text{d}\textbf{r}\label{energy_density}
\end{align}
\end{subequations}
Note that the Hartree term only depends on the total charge density of the molecular system, whereas the exchange--correlation functional can depend on both the charge and spin density and their gradients.

\section{QUASI-ENERGY FORMULATION OF OPEN-SHELL MC-srDFT}\label{QUASI-ENERGY}

\subsection{Open-shell singlet linear response}\label{Linear_rsp}
For an arbitrary observable without explicit time dependence and related to the expectation value of an operator, $\langle\hat{A}\rangle$, the value of the observable becomes time-dependent with the introduction of an external time-dependent perturbation.\cite{salek2002density} 
Assuming such perturbations can be described as discrete sums of monochromatic oscillating electromagnetic fields, the perturbation can be formulated in terms of its discrete Fourier components\cite{christiansen1998response},
\begin{align}
    \hat{V}\left(t\right)
    =\sum_{k=-N}^{N}\text{e}^{-i\omega_kt}\;\hat{V}^{\omega_k}
    =\sum_{k=-N}^{N}\text{e}^{-i\omega_kt}\;\sum_B\epsilon_B^{\omega_k}\;\hat{V}^B
    \label{perturbation_operator}
\end{align}
with $\epsilon_B^{\omega_k}$ being the perturbation strength and polarization (for multi-component operators as e.g. the dipole operator) associated with perturbation $ \hat{V}^B$ of frequency $\omega_k=2\pi k/T$, with $T$ being the least common multiple of periods of the perturbation, ensuring the Hamiltonian is periodic in time.\cite{saue2003linear}
Hermiticity of $\hat{V}\left(t\right)$ implies that perturbation operator $\hat{V}^B$ is Hermitian, i.e., $\omega_{-k} = -\omega_k$, and that $\epsilon_B^{\omega_{-k}} = (\epsilon_B^{\omega_k})^*$.
Static perturbations are included with $k=0$.
In Eq. \eqref{perturbation_operator}, $\hat{V}^B$ represents the second-quantized form of the perturbation operator
\begin{align}
    \hat{V}^{B}=\sum_{pq}V^{B}_{pq}\;\hat{O}_{pq}^{B}
\end{align}
with $V_{pq}^{B}$ being the property integrals associated with the specific perturbation and $\hat{O}_{pq}^B$ specifies the spin-symmetry of the applied one-electron perturbation: singlet or triplet.

The evolution of the now time-dependent expectation value can be expanded in orders of the  perturbation $\hat{V}\left(t\right)$,
that is, in orders of the perturbation strengths $\{ \epsilon_B^{\omega_k} \} $ \cite{rinkevicius2003restricted}
\begin{align}
    \langle\tilde{\Psi}|\hat{A}|\tilde{\Psi}\rangle=\langle\tilde{\Psi}|\hat{A}|\tilde{\Psi}\rangle^{(0)}+\langle\tilde{\Psi}|\hat{A}|\tilde{\Psi}\rangle^{(1)}+\dots+\langle\tilde{\Psi}|\hat{A}|\tilde{\Psi}\rangle^{(n)}\label{timedep_exp_val}
\end{align}
where $|\Tilde{\Psi}\rangle$ represents the time-dependent wave function, the form of which will be further investigated in Subsection \ref{Section_time_dependent_ansatz}.
In this work we focus on the first-order correction to the expectation value, i.e., the linear response
\begin{align}\label{first_order_expec}
    \langle\Tilde{\Psi}|\hat{A}|\Tilde{\Psi}\rangle^{(1)} &= \sum_{k=-N}^N\text{e}^{-i\omega_kt}\sum_B \langle\langle\hat{A};\hat{V}^{B}\rangle\rangle_{\omega_k}\;\epsilon_B^{\omega_k}
\end{align}
where $\langle\langle\hat{A};\hat{V}^{B}\rangle\rangle_{\omega_k}$ is known as the linear response function which describes the change in the expectation value of $\hat{A}$ as a consequence of the perturbation $\hat{V}^B$ at frequency ${\omega_k}$ to first-order.

In this theoretical extension of our previously published linear response of a singlet reference function\cite{fromager2013multi}, we impose the following restrictions on the system and perturbations we consider:
\begin{itemize}
    \item The \emph{spin-restricted} electronic reference configuration contains unpaired electrons, $|\Tilde{\Psi}(S>0)\rangle$.
    \item The perturbations considered are to be  totally symmetric in spin space, $\hat{O}_{pq}^X=\hat{O}_{pq}^C\equiv\hat{E}_{pq}$.
\end{itemize}
The implications of these restrictions are twofold. First, the system will inherit a non-zero spin-density but remain restricted such that the electronic state is only optimized with respect to singlet variations. 
Second, these restrictions imply that the perturbations considered do not alter the spin multiplicity of the system.

\subsection{The time-dependent MC-srDFT ansatz}\label{Section_time_dependent_ansatz}
The time-dependent MC-srDFT wave function ansatz parameterization uses a general unitary exponential form, ensuring orthonormality of the orbitals and normalization of the wave function under all possible rotations in both orbital and configuration spaces, thus permitting the use of unconstrained optimization schemes. 
Under this parametrization, the time-dependent MC-srDFT wave function becomes
\begin{align}
    |\tilde{\Psi}^{\mu}(t)\rangle=\mathrm{e}^{i\hat{\kappa}(t)}\mathrm{e}^{i\hat{S}(t)}|\Psi^{\mu}_0\rangle
\end{align}
where $|\Psi^{\mu}_0\rangle$ is the optimized range-separated reference-state wave function and $|\tilde{\Psi}^{\mu}(t)\rangle$ is the phase-isolated time-dependent wave function. 
In the chosen ansatz, the time dependence of the long-range multiconfigurational wave function resides exclusively in the time-dependent orbital rotation operator, $\hat{\kappa}(t)$, and the time-dependent configuration rotation operator, $\hat{S}(t)$,
\begin{align}
    \hat{\kappa}(t) & =\sum_{p>q}\left(\kappa_{pq}(t)\hat{E}_{pq}+\kappa_{pq}^{*}(t)\hat{E}_{pq}^{\dagger}\right)\\
    \hat{S}(t) & =\sum_{i>0}\left(S_{i}(t)\hat{R}_{i}+S_{i}^{*}(t)\hat{R}_{i}^{\dagger}\right)
\end{align}
where $\hat{E}_{pq}=\hat{a}_{p\alpha}^{\dagger}\hat{a}_{q\alpha}+\hat{a}_{p\beta}^{\dagger}\hat{a}_{q\beta}$ represents a one-electron singlet excitation operator, $\hat{E}_{pq}^{\dagger}$ denotes its Hermitian adjoint representing the corresponding de-excitation operator, and $\kappa_{pq}(t)$ is an orbital rotation amplitude, with the sum restricted to non-redundant pairs. 
The state-transfer operator $\hat{R}_{i}=|i\rangle\langle\Psi^{\mu}_0|$ represents an excitation from $|\Psi^{\mu}_0\rangle$ to the $i$th state of an orthonormal basis for the orthogonal complement of $|\Psi^{\mu}_0\rangle$, and $S_{i}(t)$ is the corresponding configuration rotation amplitude. 
Restricting the perturbing frequencies to integer multiples of a common frequency makes the external perturbation, and hence the total Hamiltonian, periodic. 
The phase-isolated wave function therefore exhibits the same periodicity within the adiabatic exchange--correlation approximation, implying that the orbital and configuration rotation parameters are periodic functions of time. Consequently, the wave function parameters may be expanded in a Fourier series,
\begin{align}
    \hat{\kappa}(t) & =\sum_{k=-N}^{N}\mathrm{e}^{-i\omega_{k}t}\hat{\kappa}^{\omega_{k}}\\
    \hat{S}(t) & =\sum_{k=-N}^{N}\mathrm{e}^{-i\omega_{k}t}\hat{S}^{\omega_{k}}
\end{align}
where the wave function parameters have now become frequency dependent,
\begin{align}
    \hat{\kappa}^{\omega_{k}} & =\sum_{p>q}\left(\kappa_{pq}^{\omega_{k}}\hat{E}_{pq}+\left(\kappa_{pq}^{-\omega_{k}}\right)^{*}\hat{E}_{pq}^{\dagger}\right)\\
    \hat{S}^{\omega_{k}} & =\sum_{i>0}\left(S_{i}^{\omega_{k}}\hat{R}_{i}+\left(S_{i}^{-\omega_{k}}\right)^{*}\hat{R}_{i}^{\dagger}\right)
\end{align}
With the applied field, the parameters themselves become field dependent and can be expressed as a Taylor expansion in the field-strength parameters around $\epsilon=0$, here shown to first order, with the zeroth-order terms omitted as they vanish at zero field,
\begin{align}
    \hat{\kappa}(t;\epsilon) & =\sum_{k=-N}^{N}\mathrm{e}^{-i\omega_{k}t}\sum_{x}\epsilon_{x}^{\omega_{k}}\hat{\kappa}_{x}^{\omega_{k}}\\
\hat{S}(t;\epsilon) & =\sum_{k=-N}^{N}\mathrm{e}^{-i\omega_{k}t}\sum_{x}\epsilon_{x}^{\omega_{k}}\hat{S}_{x}^{\omega_{k}}
\end{align}
In accordance with Wigner's $2n+1$ rule for a fully variational wave function, the first-order response of the wave function parameters suffices to describe the second-order response properties of a given system.

\subsection{Quasi-energy response functions}
The introduction of a time-dependent perturbation renders the conventional variational principle inapplicable. 
To formulate a time-dependent analogue, the time-averaged quasi-energy of the system is introduced
\begin{align}\label{quasi_longshort}
    \left\{ Q^{\mu}\right\} _{T} & =\frac{1}{T}\int_{-T/2}^{T/2}\left(Q^{\mathrm{lr}}(t)+Q^{\mathrm{sr}}(t)\right)\,\text{d}t\nonumber\\
 & =\frac{1}{T}\int_{-T/2}^{T/2}\left\langle \tilde{\Psi}^{\mu}(t)\left|\hat{H}^{\mathrm{lr}}+\hat{V}(t)-i\frac{\partial}{\partial t}\right|\tilde{\Psi}^{\mu}(t)\right\rangle \,\text{d}t\nonumber\\
 & \quad+\frac{1}{T}\int_{-T/2}^{T/2}\left(E_{\mathrm{H}}^{\mathrm{sr}}[\rho(t)]+E_{\mathrm{xc}}^{\mathrm{sr}}[\xi(t)]\right)\,\text{d}t
\end{align}
where $\rho_{\mathrm{C}}(t)$ is the total time-dependent electron density and $\xi(t)$ is the set of time-dependent densities on which the short-range exchange--correlation functional depends.
To obtain the linear response function of the wave function parameters to the external perturbation, the time-averaged quasi-energy is expanded to second order in the field strengths
\begin{align}
    \left\{ Q^{\mu}\right\} _{T} & =\left\{ Q^{(0),\mu}\right\} _{T}\Bigg|_{\epsilon=0}\nonumber\\
 & +\sum_{k=-N}^{N}\sum_{K}\epsilon_{K}^{\omega_{k}}\left\{ Q_{K}^{(1),\mu}(\omega_{k})\right\} _{T}\Bigg|_{\epsilon=0}\nonumber\\
 & +\frac{1}{2}\sum_{k,l=-N}^{N}\sum_{K,L}\epsilon_{K}^{\omega_{k}}\epsilon_{L}^{\omega_{l}}\left\{ Q_{KL}^{(2),\mu}(\omega_{k},\omega_{l})\right\} _{T}\Bigg|_{\epsilon=0}
\end{align}
where the superscript $(n)$ denotes the collective order of the wave function parameters for which the quasi-energy has been constructed.
In the quasi-energy formulation of response theory, the linear response function corresponds to the total second-order derivative of the time-averaged
quasi-energy with respect to the perturbation parameters
\begin{align}
    \left\langle \left\langle \hat{K};\hat{L}\right\rangle \right\rangle _{\omega_{k}}\equiv\frac{\mathrm{d}^{2}\left\{ Q^{\mu}\right\} _{T}}{\mathrm{d}\epsilon_{K}^{-\omega_{k}}\mathrm{d}\epsilon_{L}^{\omega_{k}}}\Bigg|_{\epsilon=0}
\end{align}
The long-range contribution in Eq. \ref{quasi_longshort} has the same form as the MCSCF quasi-energy, with the two-electron integrals replaced by long-range integrals, and we refer to Refs. \citenum{jo1988linear} for a detailed description.
Since the short-range Hartree and exchange--correlation contributions are density functionals rather than expectation values of operators, their time dependence cannot be obtained directly from a BCH expansion.
Instead, the time-dependent densities are expanded using the BCH formula, and the functionals are expanded in functional Taylor series around the reference-state densities $\rho_{\mathrm{X}}^{(0)}$.
Each density, including $\rho_{\mathrm{C}}$, is the expectation value of a density operator $\hat{\rho}_{\mathrm{X}}$, so that
\begin{align}
    \rho_{\text{X}}(\textbf{r},t) & =\langle\tilde{\Psi}^{\mu}(t)|\hat{\rho}^{\text{X}}|\tilde{\Psi}^{\mu}(t)\rangle\nonumber\\
 & =\langle\Psi^{\mu}_0|\text{e}^{-i\hat{S}(t)}\text{e}^{-i\hat{\kappa}(t)}\hat{\rho}^{\text{X}}\text{e}^{i\hat{\kappa}(t)}\text{e}^{i\hat{S}(t)}|\Psi^{\mu}_0\rangle\nonumber\\
 & =\langle\Psi^{\mu}_0|\hat{\rho}^{\text{X}}+i\left[\hat{\rho}^{\text{X}},\hat{\kappa}(t)\right]+i\left[\hat{\rho}^{\text{X}},\hat{S}(t)\right]\nonumber\\
 & -\frac{1}{2}\left[\left[\hat{\rho}^{\text{X}},\hat{\kappa}(t)\right],\hat{\text{\ensuremath{\kappa}}}(t)\right]-\frac{1}{2}\left[\left[\hat{\rho}^{\text{X}},\hat{S}(t)\right],\hat{S}(t)\right]\nonumber\\
 & -\left[\left[\hat{\rho}^{\text{X}},\hat{\kappa}(t)\right],\hat{S}(t)\right]+\dots|\Psi^{\mu}_0\rangle
\end{align}
Collecting terms by order in the wave function parameters, we write $\rho_{\mathrm{X}}(\textbf{r},t)=\rho_{\text{X}}^{(0)}+\delta\rho(\textbf{r},t)$ with
\begin{subequations}
\begin{align}
    \delta\rho_{\text{X}} & =\rho_{\text{X}}^{(1)}+\rho_{\text{X}}^{(2)}+\dots\\
    \rho_{\text{X}}^{(1)} & =\rho_{\text{X}}^{(1),\kappa}+\rho_{\text{X}}^{(1),S}\\
    \rho_{\text{X}}^{(2)} & =\rho_{\text{X}}^{(2),\kappa\kappa}+\rho_{\text{X}}^{(2),SS}+\rho_{\text{X}}^{(2),\kappa S}
\end{align}
\end{subequations}
where
\begin{subequations}
\begin{align}
    \rho_{\text{X}}^{(0)} & =\langle\Psi^{\mu}_0|\hat{\rho}^{\text{X}}|\Psi^{\mu}_0\rangle\\
    \rho_{\text{X}}^{(1),\kappa} & =i\langle\Psi^{\mu}_0|\left[\hat{\rho}^{\text{X}},\hat{\kappa}(t)\right]|\Psi^{\mu}_0\rangle\\
    \rho_{\text{X}}^{(1),S} & =i\langle\Psi^{\mu}_0|\left[\hat{\rho}^{\text{X}},\hat{S}(t)\right]|\Psi^{\mu}_0\rangle\\
    \rho_{\text{X}}^{(2),\kappa\kappa} & =-\frac{1}{2}\langle\Psi^{\mu}_0|\left[\left[\hat{\rho}^{\text{X}},\hat{\kappa}(t)\right],\hat{\text{\ensuremath{\kappa}}}(t)\right]|\Psi^{\mu}_0\rangle\\
    \rho_{\text{X}}^{(2),SS} & =-\frac{1}{2}\langle\Psi^{\mu}_0|\left[\left[\hat{\rho}^{\text{X}},\hat{S}(t)\right],\hat{\text{\ensuremath{S}}}(t)\right]|\Psi^{\mu}_0\rangle\\
    \rho_{\text{X}}^{(2),\kappa S} & =-\langle\Psi^{\mu}_0|\left[\left[\hat{\rho}^{\text{X}},\hat{\kappa}(t)\right],\hat{\text{\ensuremath{S}}}(t)\right]|\Psi^{\mu}_0\rangle
\end{align}
\end{subequations}
The order of the commutators in $\rho_{\mathrm{X}}^{(2),\kappa S}$ follows from the order of the exponential operators in the ansatz.
Inserting $\delta\rho$ into the functional Taylor expansions around the reference-state densities to second-order gives
\begin{align}
    E_{\text{H}}^{\text{sr}}\left[\rho_{\text{C}}(\textbf{r},t)\right] & =E_{\text{H}}^{\text{sr}}\left[\rho_{\text{C}}^{(0)}\right]+\int v_{\text{H},\text{C}}^{\text{sr}}(\textbf{r})\delta\rho_{\text{C}}(\textbf{r},t)\,\text{d}r\nonumber\\
    &+\frac{1}{2}\int\int K_{\text{H},\text{CC}}^{\text{sr}}(\textbf{r},\textbf{r}')\nonumber\\
    &\times\delta\rho_{\text{C}}(\textbf{r},t)\delta\rho_{\text{C}}(r',t)\,\text{d}\textbf{r}\text{d}\textbf{r}'\\
    E_{\text{xc}}^{\text{sr}}\left[\rho_{\text{X}}(\textbf{r},t)\right] & =E_{\text{xc}}^{\text{sr}}\left[\rho_{\text{X}}^{(0)}\right]+\sum_{\text{X}}\int v_{\text{xc},\text{X}}^{\text{sr}}(\textbf{r})\delta\rho_{\text{X}}(\textbf{r},t)\,\text{d}\textbf{r}\nonumber\\
    & +\frac{1}{2}\sum_{\text{XY}}\int\int K_{\text{xc},\text{XY}}^{\text{sr}}(\textbf{r},\textbf{r}')\nonumber\\
    &\times\delta\rho_{\text{X}}(\textbf{r},t)\delta\rho_{\text{Y}}(\textbf{r}',t)\,\text{d}\textbf{r}\text{d}\textbf{r}'
\end{align}
with the short-range Hartree and exchange--correlation potentials and kernels
\begin{subequations}
\begin{align}
    v_{\text{H},\text{C}}^{\text{sr}}(\textbf{r}) & =\frac{\delta E_{\text{H}}^{\text{sr}}}{\delta\rho_{\text{C}}(\textbf{r})}\Bigg|_{\rho_{0}},\:K_{\text{H},\text{CC}}^{\text{sr}}(\textbf{r},\textbf{r}')=\frac{\delta^{2}E_{\text{H}}^{\text{sr}}}{\delta\rho_{\text{C}}(\textbf{r})\delta\rho_{\text{C}}(\textbf{r}')}\Bigg|_{\rho_{0}}\\
    v_{\text{xc},\text{X}}^{\text{sr}}(\textbf{r}) & =\frac{\delta E_{\text{xc}}^{\text{sr}}}{\delta\rho_{\text{X}}(\textbf{r})}\Bigg|_{\rho_{0}},\:K_{\text{xc},\text{XY}}^{\text{sr}}(\textbf{r},\textbf{r}')=\frac{\delta^{2}E_{\text{xc}}^{\text{sr}}}{\delta\rho_{\text{X}}(\textbf{r})\delta\rho_{\text{Y}}(\textbf{r}')}\Bigg|_{\rho_{0}}
\end{align}
\end{subequations}
For notational simplicity, the exchange--correlation functional is written as depending only on the densities $\rho_{\mathrm{X}}$ and not on their gradients etc.
Since $E_{\mathrm{H}}^{\mathrm{sr}}$ is quadratic in the density, its expansion is exact at second order, whereas the exchange--correlation expansion is truncated at the second order in accordance with Wigner's rule.
From the Taylor expansion of the short-range functionals two types of contributions will alter the quasi-energy: the contributions linear in the density adds to the reference state Hamiltonian as an expectation type contribution over an effective linear operator. 
The term quadratic in the density will instead give a special non-linear kernel contribution.
Requiring $\{Q^{\mu}\}_{T}$ to be stationary with respect to all wave function parameters, and differentiating the stationarity conditions with respect to $\epsilon_{L}^{\omega_{k}}$ at zero field, gives the linear response equations

\begin{align}
    \left(\boldsymbol{E}^{[2],\mu}-\omega_{k}\boldsymbol{S}^{[2],\mu}\right)\boldsymbol{\Lambda}_{L}^{\omega_{k}}=i\boldsymbol{L}^{[1]}
\end{align}
where $\boldsymbol{\Lambda}^{\omega_{k}}=\text{\ensuremath{\sum_{L}\epsilon_{L}^{\omega_{k}}\boldsymbol{\Lambda}_{L}^{\omega_{k}}}}$ contains the first-order amplitudes and $\boldsymbol{L}^{[1]}$ is the property gradient. 
As the interest in this paper is the poles or excitation energies of the system, this gives rise to the generalized eigenvalue problem
\begin{align}
    \left(\boldsymbol{E}^{[2],\mu}-\omega_{k}\boldsymbol{S}^{[2],\mu}\right)\boldsymbol{\Lambda}_{L}^{\omega_{k}}=\boldsymbol{0}
\end{align}
The electronic Hessian and generalized metric are independent of the perturbation and have the block structure
\begin{align}
    E^{[2],\mu}=\left|\begin{array}{cc}
\boldsymbol{A}^{\mu} & \boldsymbol{B}^{\mu}\\
\boldsymbol{B}^{\mu*} & \boldsymbol{A}^{\mu*}
\end{array}\right|,\quad\boldsymbol{S}^{[2],\mu}=\left|\begin{array}{cc}
\boldsymbol{\Sigma}^{\mu} & \boldsymbol{\Delta}^{\mu}\\
-\boldsymbol{\Delta}^{\mu*} & -\boldsymbol{\Sigma}^{\mu*}
\end{array}\right|
\end{align}
For an MCSCF wave function, the blocks are defined in Ref. \citenum{jo1988linear}. 
In MC-srDFT, $\boldsymbol{\Sigma}^{\mu}$ and $\boldsymbol{\Delta}^{\mu}$ are unchanged as these depend only on the reference-state parameterization, whereas $\boldsymbol{A}^{\mu}$ and $\boldsymbol{B}^{\mu}$ also contain the short-range potential and kernel contributions.\cite{kjellgren2019triplet}
This modification for enabling the MC-srDFT open-shell singlet linear response will be further investigated in the next section.

\subsection{Short-range Hessian contributions}
From the Taylor expansion of the short-range functionals, it was found that two contributions from the functionals will enter the electronic Hessian; a linear term and a non-linear term. 
Furthermore, since the short-range Hartree terms only dependent on the total density no new contributions will emerge and thus only the short-range exchange--correlation terms need modifications. 
Based on the expansion a set of short-range singlet operators can be constructed,

\begin{align}
^{\mathrm{l}}\hat{V}_{\mathrm{xc}}^{\mathrm{sr}} & =\sum_{X}\int v_{\text{xc},\text{X}}^{\text{sr}}(\textbf{r})\hat{\rho}_{\mathrm{X}}\,\mathrm{d}\textbf{r}\\
^{\mathrm{\mathrm{nl}}}\hat{V}_{\mathrm{xc}}^{\mathrm{sr}}[\hat{O}] & =\sum_{XY}\int\int\hat{\rho}_{\mathrm{X}}K_{\text{xc},\text{XY}}^{\text{sr}}(\textbf{r},\textbf{r}')\nonumber\\
 & \times\langle\Psi^{\mu}_0|\left[\hat{\rho}_{\mathrm{Y}},\hat{O}\right]|\Psi^{\mu}_0\rangle\,\mathrm{d}\textbf{r}\mathrm{d}\textbf{r}'
\end{align}
For an MC-srDFT wave function, the MCSCF Hessian subblocks (Ref. \citenum{jo1988linear}) are modified by adding the separated short-range Hartree and short-range exchange--correlation contributions.
Since the Hartree contribution is unchanged due to its dependence on the charge density alone and thus no new changes to this part of the electronic Hessian is needed.
We therefore examine the exchange--corelation contributions in isolation going forward.
Utilizing the short-range operators as defined above, the isolated exchange--correlation contributions are defined as,
\begin{widetext}
\begin{align}
\boldsymbol{A}^{\mathrm{xc}} & =\left(\begin{array}{cc}
\langle0|\left[\hat{R}_{i}^{\dagger},\left[^{\text{l}}\hat{V}_{\mathrm{xc}}^{\mathrm{sr}},\hat{R}_{j}\right]+{}^{\mathrm{nl}}\hat{V}_{\mathrm{xc}}^{\mathrm{sr}}[\hat{R}_{j}]\right]|0\rangle & \langle0|\left[\hat{R}_{i}^{\dagger},\left[^{\text{l}}\hat{V}_{\mathrm{xc}}^{\mathrm{sr}},\hat{E}_{rs}\right]+{}^{\mathrm{nl}}\hat{V}_{\mathrm{xc}}^{\mathrm{sr}}[\hat{E}_{rs}]\right]|0\rangle\\
\langle0|\left[\left[\hat{E}_{pq}^{\dagger},{}^{\text{l}}\hat{V}_{\mathrm{xc}}^{\mathrm{sr}}\right],\hat{R}_{j}\right]|0\rangle+\langle0|\left[\hat{E}_{pq}^{\dagger},{}^{\mathrm{nl}}\hat{V}_{\mathrm{xc}}^{\mathrm{sr}}[\hat{R}_{j}]\right]|0\rangle & \langle0|\left[\hat{E}_{pq}^{\dagger},\left[^{\text{l}}\hat{V}_{\mathrm{xc}}^{\mathrm{sr}},\hat{E}_{rs}\right]+{}^{\mathrm{nl}}\hat{V}_{\mathrm{xc}}^{\mathrm{sr}}[\hat{E}_{rs}]\right]|0\rangle
\end{array}\right)\\
\boldsymbol{B}^{\mathrm{xc}} & =\left(\begin{array}{cc}
\langle0|\left[\hat{R}_{i}^{\dagger},{}^{\mathrm{nl}}\hat{V}_{\mathrm{xc}}^{\mathrm{sr}}[\hat{R}_{j}^{\dagger}]\right]|0\rangle & \langle0|\left[\hat{R}_{i}^{\dagger},\left[^{\text{l}}\hat{V}_{\mathrm{xc}}^{\mathrm{sr}},\hat{E}_{rs}^{\dagger}\right]+{}^{\mathrm{nl}}\hat{V}_{\mathrm{xc}}^{\mathrm{sr}}[\hat{E}_{rs}^{\dagger}]\right]|0\rangle\\
\langle0|\left[\left[\hat{E}_{pq}^{\dagger},{}^{\text{l}}\hat{V}_{\mathrm{xc}}^{\mathrm{sr}}\right],\hat{R}_{j}^{\dagger}\right]|0\rangle+\langle0|\left[\hat{E}_{pq}^{\dagger},{}^{\mathrm{nl}}\hat{V}_{\mathrm{xc}}^{\mathrm{sr}}[\hat{R}_{j}^{\dagger}]\right]|0\rangle & \langle0|\left[\hat{E}_{pq}^{\dagger},\left[^{\text{l}}\hat{V}_{\mathrm{xc}}^{\mathrm{sr}},\hat{E}_{rs}^{\dagger}\right]+{}^{\mathrm{nl}}\hat{V}_{\mathrm{xc}}^{\mathrm{sr}}[\hat{E}_{rs}^{\dagger}]\right]|0\rangle
\end{array}\right)
\end{align}
\end{widetext}
where $|0\rangle=|\Psi_{0}^{\mu}\rangle$ for notational simplicity.
Contraction with an orbital or CI trial vector gives rise to the sigma vectors $\sigma_{i}^{\lambda}=\sum_{j}E_{ij}^{[2]}b_{j}^{\lambda}$, where $\lambda$ denotes an orbital or CI trial vector.
Splitting the trial vectors into independent CI and orbital trial vectors gives the following trial vector structure

\begin{align}
    b^{c}=\left(\begin{array}{c}
S\\
0\\
S^{*}\\
0
\end{array}\right),\;b^{o}=\left(\begin{array}{c}
0\\
\kappa\\
0\\
\kappa^{*}
\end{array}\right)
\end{align}
Contracting the independent trial vectors with the electronic Hessian gives the following sigma vector contributions from the short-range
exchange--correlation functional from a CI trial vector
\begin{align}
\sigma^{c}_\mathrm{xc}=\left(\begin{array}{c}
\langle i|{}^{\text{l}}\hat{V}_{\mathrm{xc}}^{\mathrm{sr}}|B\rangle-b_{i}\langle0|{}^{\text{l}}\hat{V}_{\mathrm{xc}}^{\mathrm{sr}}|0\rangle+\langle i|{}^{\mathrm{nl}}\hat{V}_{\mathrm{xc}}^{\mathrm{sr}}[\hat{S}^\omega]|0\rangle\\
-C_{i}^{(0)}\langle0|{}^{\mathrm{nl}}\hat{V}_{\mathrm{xc}}^{\mathrm{sr}}[\hat{S}^\omega]|0\rangle\\
\langle0|\left[\hat{E}_{pq}^{\dagger},{}^{\text{l}}\hat{V}_{\mathrm{xc}}^{\mathrm{sr}}\right]|B\rangle-\langle \bar{B}|\left[\hat{E}_{pq}^{\dagger},{}^{\text{l}}\hat{V}_{\mathrm{xc}}^{\mathrm{sr}}\right]|0\rangle\\
+\langle0|\left[\hat{E}_{pq}^{\dagger},{}^{\mathrm{nl}}\hat{V}_{\mathrm{xc}}^{\mathrm{sr}}[\hat{S}^\omega]\right]|0\rangle\\
\langle \bar{B}|{}^{\text{l}}\hat{V}_{\mathrm{xc}}^{\mathrm{sr}}|i\rangle-b_{i}^{*}\langle0|{}^{\text{l}}\hat{V}_{\mathrm{xc}}^{\mathrm{sr}}|0\rangle-\langle0|{}^{\mathrm{nl}}\hat{V}_{\mathrm{xc}}^{\mathrm{sr}}[\hat{S}^\omega]|i\rangle\\
+C_{i}^{(0)}\langle0|{}^{\mathrm{nl}}\hat{V}_{\mathrm{xc}}^{\mathrm{sr}}[\hat{S}^\omega]|0\rangle\\
\langle0|\left[\hat{E}_{pq},{}^{\text{l}}\hat{V}_{\mathrm{xc}}^{\mathrm{sr}}\right]|B\rangle-\langle \bar{B}|\left[\hat{E}_{pq},{}^{\text{l}}\hat{V}_{\mathrm{xc}}^{\mathrm{sr}}\right]|0\rangle\\
+\langle0|\left[\hat{E}_{pq},{}^{\mathrm{nl}}\hat{V}_{\mathrm{xc}}^{\mathrm{sr}}[\hat{S}^\omega]\right]|0\rangle
\end{array}\right)
\end{align}
where $|B\rangle=\sum_{j}S_{j}|j\rangle$ and $\langle\bar{B}|=\sum_j\langle j|S_j^*$. 
Likewise for an orbital trial vector, the sigma vector contributions become
\begin{align}
\sigma^{o}_\mathrm{xc}=\left(\begin{array}{c}
\langle i|{}^{\text{l}}\hat{\tilde{V}}_{\mathrm{xc}}^{\mathrm{sr}}+{}^{\mathrm{nl}}\hat{V}_{\mathrm{xc}}^{\mathrm{sr}}[\hat{\kappa}^\omega]|0\rangle-C_{i}^{(0)}\langle0|{}^{\text{l}}\hat{\tilde{V}}_{\mathrm{xc}}^{\mathrm{sr}}+{}^{\mathrm{nl}}\hat{V}_{\mathrm{xc}}^{\mathrm{sr}}[\hat{\kappa}^\omega]|0\rangle\\
\langle0|\left[\hat{E}_{pq}^{\dagger},{}^{\text{l}}\hat{\tilde{V}}_{\mathrm{xc}}^{\mathrm{sr}}+{}^{\mathrm{nl}}\hat{V}_{\mathrm{xc}}^{\mathrm{sr}}[\hat{\kappa}^\omega]\right]|0\rangle\\
-\langle0|{}^{\text{l}}\hat{\tilde{V}}_{\mathrm{xc}}^{\mathrm{sr}}+{}^{\mathrm{nl}}\hat{V}_{\mathrm{xc}}^{\mathrm{sr}}[\hat{\kappa}^\omega]|i\rangle+C_{i}^{(0)}\langle0|{}^{\text{l}}\hat{\tilde{V}}_{\mathrm{xc}}^{\mathrm{sr}}+{}^{\mathrm{nl}}\hat{V}_{\mathrm{xc}}^{\mathrm{sr}}[\hat{\kappa}^\omega]|0\rangle\\
\langle0|\left[\hat{E}_{pq},{}^{\text{l}}\hat{\tilde{V}}_{\mathrm{xc}}^{\mathrm{sr}}+{}^{\mathrm{nl}}\hat{V}_{\mathrm{xc}}^{\mathrm{sr}}[\hat{\kappa}^\omega]\right]|0\rangle
\end{array}\right)
\end{align}
where the one-index transformed linear term is defined as
\begin{align}
    ^{\mathrm{l}}\hat{\tilde{V}}_{\mathrm{xc}}^{\mathrm{sr}} &= \left[^{\mathrm{l}}\hat{V}_{\mathrm{xc}}^{\mathrm{sr}},\hat{\kappa}^\omega\right]\nonumber\\
    &= \sum_X\sum_{pq}\sum_t\int\left(\,v_{\mathrm{xc},X}^{\mathrm{sr}}\Omega_{pt}K_{tq}-K_{pt}v_{\mathrm{xc},X}^{\mathrm{sr}}\Omega_{tq}\right)\mathrm{d}\textbf{r}\,\hat{O}^X_{pq}
\end{align}
The perturbed densities which enter the non-linear contributions are
defined as 
\begin{align}
\rho_{\text{X}}^{(1),\kappa} & =i\langle 0|\left[\hat{\rho}^{\text{X}},\sum_{t>u}\left(\kappa_{tu}\hat{E}_{tu}+\kappa_{tu}^{*}\hat{E}_{tu}^{\dagger}\right)\right]|0\rangle\nonumber\\
 & =i\sum_{pq}\sum_{t}\left(K_{pt}D^X_{tq}-K_{tq}D^X_{pt}\right)\Omega_{pq}\\
\rho_{\text{X}}^{(1),S} & =i\langle0|\left[\hat{\rho}^{\text{X}},\sum_{j>0}\left(S_{j}\hat{R}_{j}+S_{j}^{*}\hat{R}_{j}^{\dagger}\right)\right]|0\rangle\nonumber\\
 & =i\langle0|\hat{\rho}^X|B\rangle-i\langle \bar{B}|\hat{\rho}^X|0\rangle
\end{align}
with the non-symmetric transformation matrix with elements $K_{tu}=\kappa_{tu}^\omega$ and $K_{ut}=\kappa_{tu}^{-\omega}$ for $t>u$.

\section{COMPUTATIONAL DETAILS}\label{Comp}
The \ce{[Ni(H2O)6]^2+} molecule was optimized with the B3LYP\cite{lee1988,becke1993,stephens1994} functional and def2-TZVP\cite{weigend2005} basis set in the triplet state, using unrestricted KS-DFT in the ORCA 5.0.4 program.\cite{neese2022} 
The default resolution of identity was disabled. 

Using this optimized structure, a CAS(8,10)--srPBE calculation was performed using the srLDA\cite{toulouse2004,paziani2006} and srPBEgws\cite{Goll2006} in a cc-pVDZ\cite{dunning1989,balabanov2005a} basis set.
The srPBEgws functional is abbreviated srPBE in the following.
This active spaces contains the eight \emph{d}-electrons expected for a Ni(II) \emph{d}$^{8}$ system and the five \emph{d}-orbitals were included together with an additional "double $d$-shell", leaving the final active space to be CAS(8,10).
The character of the orbitals were confirmed by their Mulliken populations combined with visual inspection.
The wave functions were obtained for a range of $\mu$-values, ranging from $\mu$ = 0.6 to $\mu=1.0$ in steps of 0.1.
In one case ($\mu = 1.0$), we also conducted a calculation with aug-cc-pVTZ basis set\cite{kendall1992}. The largest $\mu$-value was chosen since this is expected to be most sensitive to the basis set choice. 
However, the effect of increasing the basis set was rather small (Table S5 in the supporting information) and we therefore focus on the cc-pVDZ results here.    
For $\mu$-values lower than $\mu=0.6$, the natural occupation numbers of the orbitals within the active spaces were esssentially 2, 1 and 0 and it became difficult to converge with the employed CAS(8,10) active space.
 We additionally performed two linear response calculations with B3LYP, PBE0\cite{pbe0} and PBE\cite{Perdew1996}.
All MC-srDFT and KS-DFT linear response calculations were performed using the Tamm-Dancoff approximation in a development version of the DALTON program.\cite{aidas2014d,olsen2020}

\begin{table}[htb!]
\caption{Excitation energies for \ce{[Ni(H2O)6]^{2+}}  in cm$^{-1}$, calculated with cc-pVDZ and two traditional global hybrid functionals. \label{DFTtable}}
	\begin{tabular*}{\linewidth}{@{\extracolsep{\fill}}cccclc} 
		\hline
		\hline
	Transition       &  B3LYP  &  PBE0    &  PBE    &  Assignment                                                 & Experiment\cite{jorgensen1954,jorgensen1955} \\
	\hline
    1                &  11313  &  10972   &  12295  &                                                              & 8500           \\
    2                &  11318  &  10977   &  12301  &  $t^{6}_{2g}e^{2}_{g}\rightarrow t^{5}_{2g}e^{3}_{g}$ (d-d)  & 8500           \\
    3                &  11323  &  10982   &  12306  &                                                              & 8500           \\
    \hline
    4                &  18737  &  18907   &  17226  &                                                              & 13500          \\
    5                &  18746  &  18916   &  17236  &  $t^{6}_{2g}e^{2}_{g}\rightarrow t^{5}_{2g}e^{3}_{g}$  (d-d) & 13500          \\
    6                &  18751  &  18920   &  17240  &                                                              & 13500          \\
    \hline
    7                &  47789  &  53040   &  29694  &                                                             &  25300         \\
    8                &  47809  &  53061   &  29713  &  MLCT                                                       &  25300         \\    
    9                &  47823 &  53075    &  29723  &                                                             &  25300         \\
\hline
\hline
\end{tabular*}
\end{table}

\section{RESULTS}\label{Results}

We first investigate the performance of KS-DFT, employing two widely used global hybrid functionals, as well as PBE since this is the $\mu\rightarrow 0$ limit of srPBE. 
The results for the first nine transitions are shown in Table~\ref{DFTtable}.
Comparing with the experimental spectrum\cite{jorgensen1954,jorgensen1955}, these transitions would be expected to have origin in 1) the first  $^3\text{A}_{2\text{g}}\rightarrow\, ^3 \text{T}_{2\text{g}}$ multiplet at 8500 cm$^{-1}$ 2) the  $^3\text{A}_{2\text{g}}\rightarrow\, ^3 \text{T}_{1\text{g}}$ multiplet at 13500 cm$^{-1}$ , and 3) the second $^3\text{A}_{2\text{g}}\rightarrow\, 2 ^3 \text{T}_{2\text{g}}$  multiplet at 25300 cm$^{-1}$.
We will here use nomenclature from an octahedral system, although the \ce{[Ni(H2O)6]^{2+}} complex does strictly not have octahedral symmetry (we therefore also obtain nine transitions, rather than three). 

We first briefly discuss the hybrid functionals. From Table \ref{DFTtable} it can be seen that the first multiplet is slightly underestimated by B3LYP and slightly overestimated by PBE0.
The second multiplet is overestimated by both KS-DFT functionals: PBE0 overestimates this transition by approximately 5000 cm$^{-1}$, and for B3LYP the error is even higher. 
Analyzing the response vectors reveals that the first six transitions for both functionals are one-electron transitions between the $t_{2g}$  and $e_g$ \emph{d}-orbitals. 
Since the TD-DFT method, in principle, can handle these types of transitions, the discrepancies can be attributed to the approximate exchange--correlation functional and the lack of solvent effects.
Moving to the final transition, the results in Table \ref{DFTtable} indicate that the estimated transition energy is significantly higher than the experiment, ranging from +27000 to +61000, which exceeds what can be attributed to solvent effects.
Analyzing the response vectors indeed shows that the transitions 7--9 for both functionals are not within the $t_{2g}$  and $e_g$ \emph{d}-orbitals, but rather of \emph{metal-to-ligand} charge transfer (MLCT) type. 

The PBE functional shows the same behavior as B3LYP and PBE0, and correctly obtain the first $^3\text{A}_{2\text{g}}\rightarrow\, ^3 \text{T}_{2\text{g}}$ and  $^3\text{A}_{2\text{g}}\rightarrow\, ^3 \text{T}_{1\text{g}}$  transitions as \emph{d}-\emph{d} transitions, while the second $^3\text{A}_{2\text{g}}\rightarrow\, ^3 \text{T}_{2\text{g}}$ is incorrectly obtained as an MLCT excitation. The numerical result appears improved, as it is much lower than the B3LYP and PBE0 functionals; however, this is merely the well-known underestimation of charge-transfer excitation in pure GGA functionals, which artificially lowers the transition.\cite{Dreuw2004}

\begin{table}[htb!]
\caption{Excitation energies for \ce{[Ni(H2O)6]^{2+}}  in cm$^{-1}$ calculated with cc-pVDZ and $\mu=0.7$. \label{srDFTtable} }
	\begin{tabular*}{\linewidth}{@{\extracolsep{\fill}}ccclc} 
		\hline
		\hline
	Transition       &  srLDA  &srPBE  &  Assignment                                                 & Experiment\cite{jorgensen1954,jorgensen1955} \\
	\hline
    1                &      8768         &      11024        &                                                              & 8500           \\
    2                &      8772         &      11028        &  $t^{6}_{2g}e^{2}_{g}\rightarrow t^{5}_{2g}e^{3}_{g}$ (d-d)  & 8500           \\
    3                &      8776         &      11033        &                                                              & 8500           \\
    \hline
    4                &      14265        &     17561        &                                                              & 13500          \\
    5                &      14273        &     17570        &  $t^{6}_{2g}e^{2}_{g}\rightarrow t^{5}_{2g}e^{3}_{g}$  (d-d) & 13500          \\
    6                &      14278        &     17575        &                                                              & 13500          \\
    \hline
    7                &      21295        &     30551        &                                                              &  25300         \\
    8                &      21298        &     30554        &  $t^{6}_{2g}e^{2}_{g}\rightarrow t^{4}_{2g}e^{4}_{g}$ (d-d)       &  25300         \\    
    9                &      21305        &     30561        &                                                              &  25300         \\
\hline
\hline
\end{tabular*}
\end{table}

We next investigated how the CAS(8,10)--srLDA and CAS(8,10)--srPBE perform for the three multiplets of the \ce{[Ni(H2O)6]^{2+}} system.
The results are given in Table \ref{srDFTtable}.
We initially focus on one $\mu$-value, but the dependency on this value will be investigated further below.
The first six transition energies with the srPBE functional are close to the values from the global hybrd PBE0.
Interestingly, the six first srLDA excitation energies are significantly better, and generally below 1000 cm$^{-1}$ from the experimental values. 
We have also previously observed that srLDA outperforms srPBE\cite{kjellgren2019triplet,kjellgren2021} for MC-srDFT linear response calculations.
The final three transitions are the most interesting: here, both CAS(8,10)--srLDA and CAS(8,10)--srPBE perform excellently, compared to traditional KS-DFT.
Neither the srLDA nor the srPBE methods obtain an MLCT transition.
Analyzing the response vectors it shows that the transitions correspond to two electrons transitioning from the metal $3d$ $t_{2g}$ to the $e_g$ orbitals.
This double-excitation is the expected one from the second transition within the $^3\text{A}_{2\text{g}}\rightarrow\, ^3 \text{T}_{2\text{g}}$ multiplet.
Since the TD-DFT does not include this type of excitation, it is missing from the calculated UV-vis spectrum.
Clearly, this can be repaired by generalizing TD-DFT to TD-MC-srDFT, as shown here.     

\begin{figure}[b!]
    \centering
    \begin{subfigure}[b]{0.49\textwidth}
        \centering
        \includegraphics[width=\linewidth]{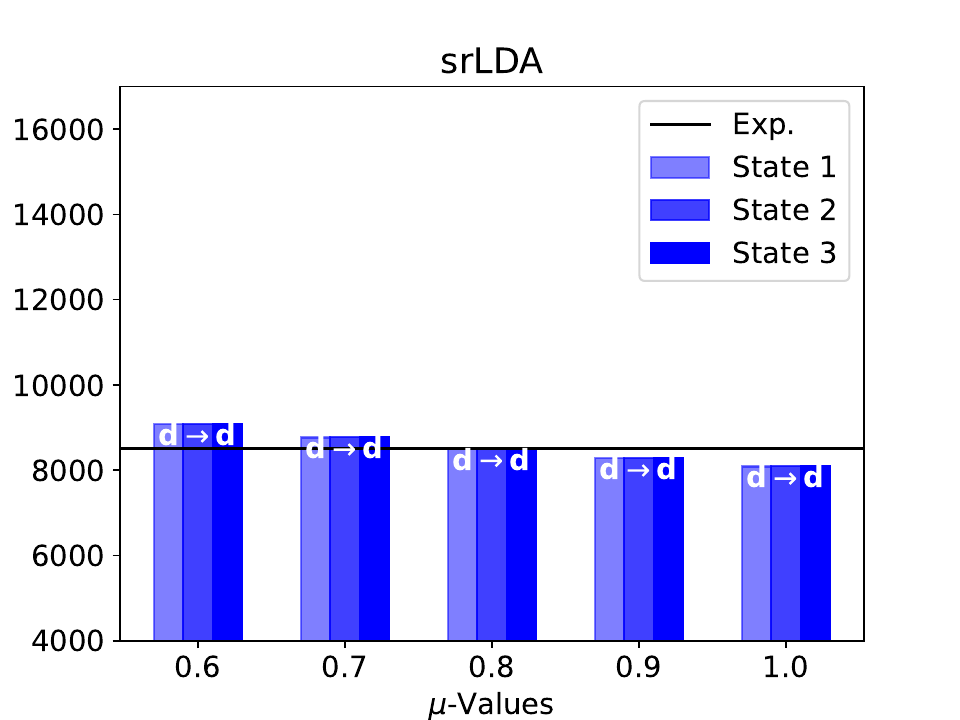}
        \caption{}
        \label{fig:1_srLDA}
    \end{subfigure}
    \begin{subfigure}[b]{0.49\textwidth}
        \centering
        \includegraphics[width=\linewidth]{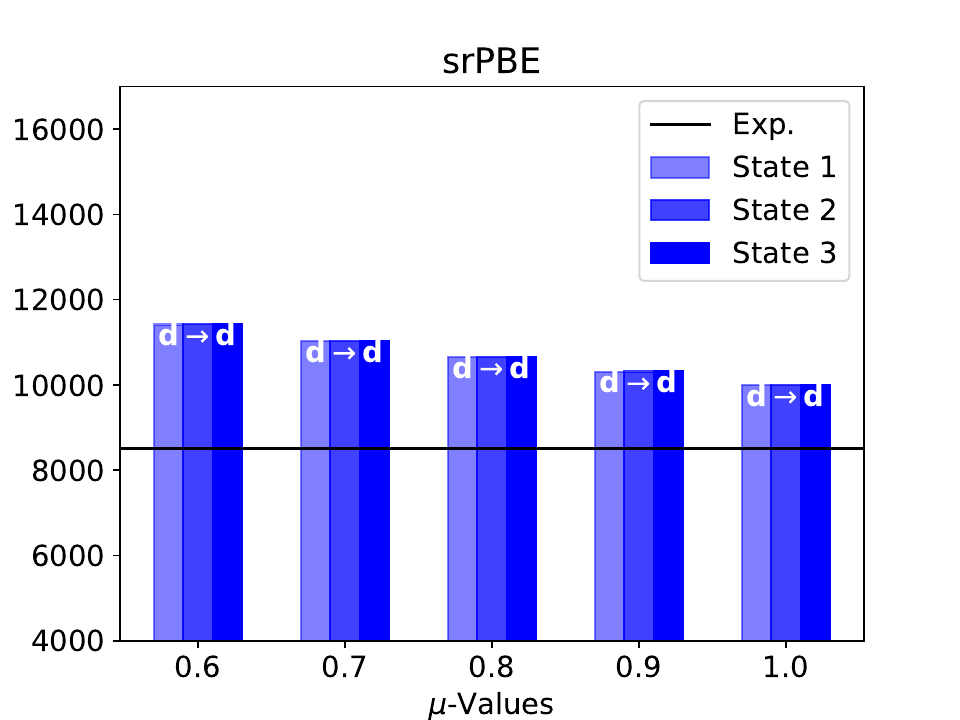}
        \caption{}
        \label{fig:1_srPBE}
    \end{subfigure}
    \caption{Excitation energies for \ce{[Ni(H2O)6]^{2+}} in cm$^{-1}$ for the first  $^3\text{A}_{2\text{g}}\rightarrow\, ^3 \text{T}_{2\text{g}}$ ($t^{6}_{2g}e^{2}_{g}\rightarrow t^{5}_{2g}e^{3}_{g}$) multiplet calculated with cc-pVDZ and srLDA (a) or srPBE (b).}
    \label{fig:mu_invistation_1}
\end{figure}

\begin{figure}[htb!]
    \centering
    \begin{subfigure}[b]{0.49\textwidth}
        \centering
        \includegraphics[width=\linewidth]{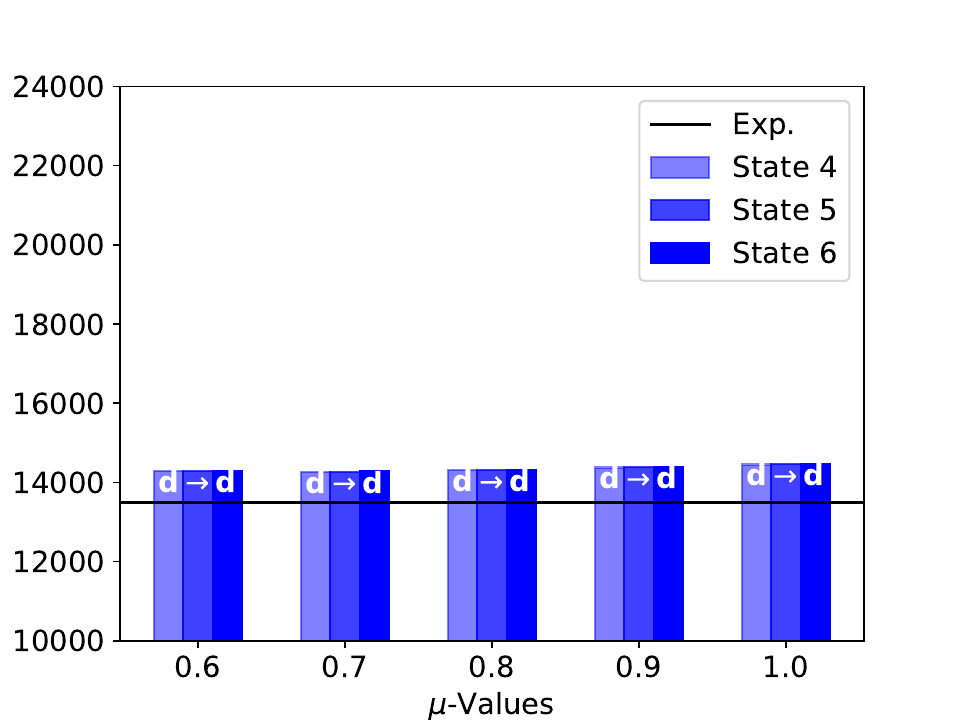}
        \caption{}
        \label{fig:2_srLDA}
    \end{subfigure}
    \begin{subfigure}[b]{0.49\textwidth}
        \centering
        \includegraphics[width=\linewidth]{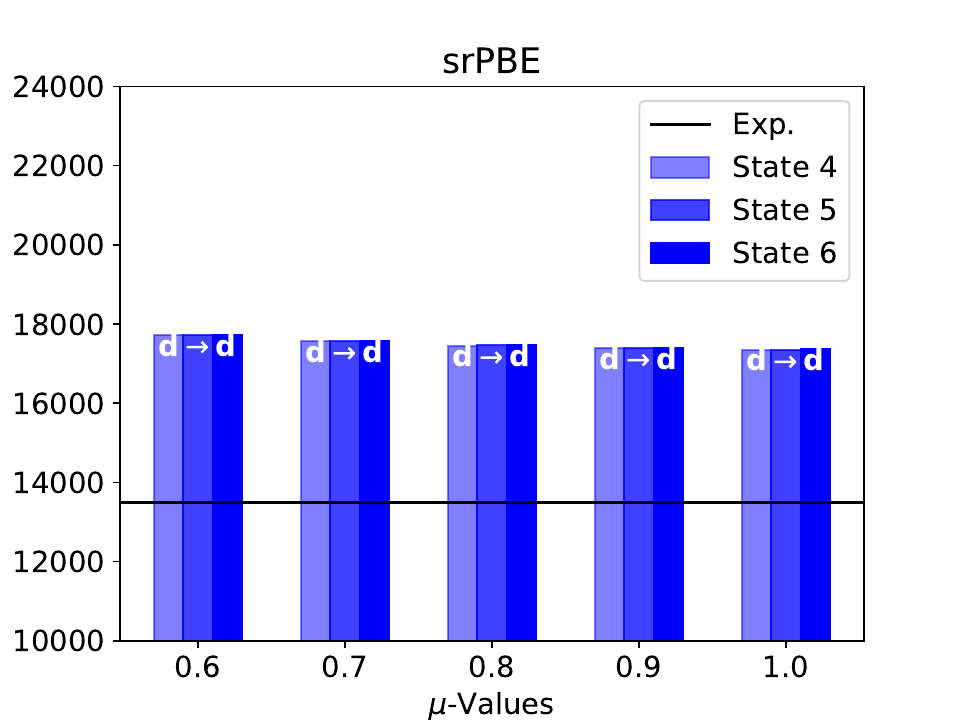}
        \caption{}
        \label{fig:2_srPBE}
    \end{subfigure}
    \caption{Excitation energies for \ce{[Ni(H2O)6]^{2+}} in cm$^{-1}$ for the first  $^3\text{A}_{2\text{g}}\rightarrow\, ^3 \text{T}_{1\text{g}}$ multiplet ($t^{6}_{2g}e^{2}_{g}\rightarrow t^{5}_{2g}e^{3}_{g}$) calculated with cc-pVDZ and srLDA (a) or srPBE (b).}
    \label{fig:mu_invistation_2}
\end{figure}

\begin{figure}[htb!]
    \centering
    \begin{subfigure}[b]{0.49\textwidth}
        \centering
        \includegraphics[width=\linewidth]{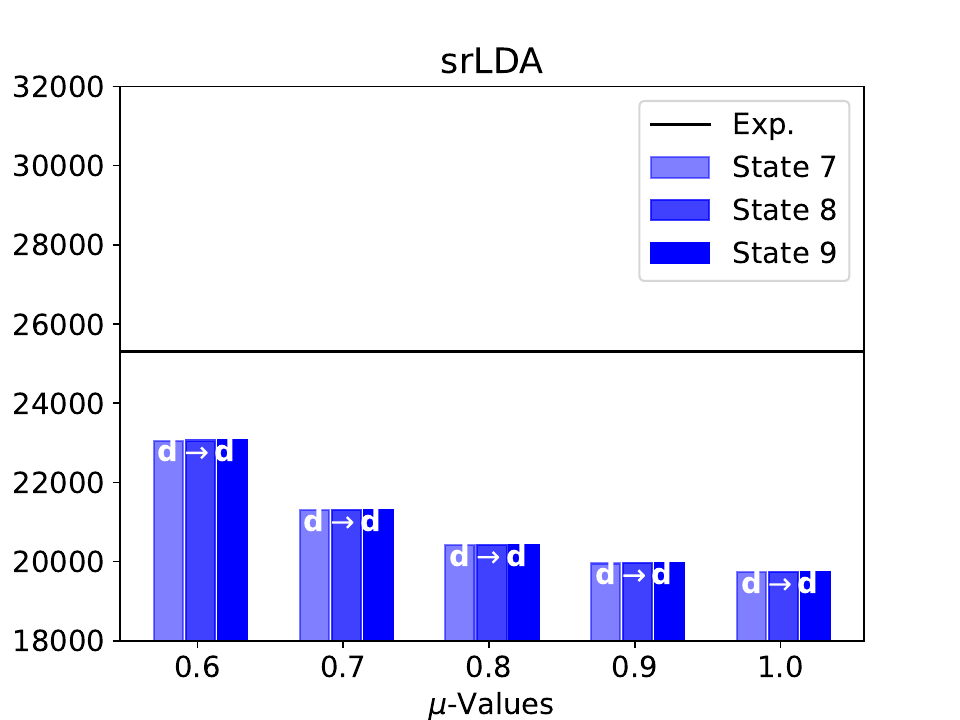}
        \caption{}
        \label{fig:3_srLDA}
    \end{subfigure}
    \begin{subfigure}[b]{0.49\textwidth}
        \centering
        \includegraphics[width=\linewidth]{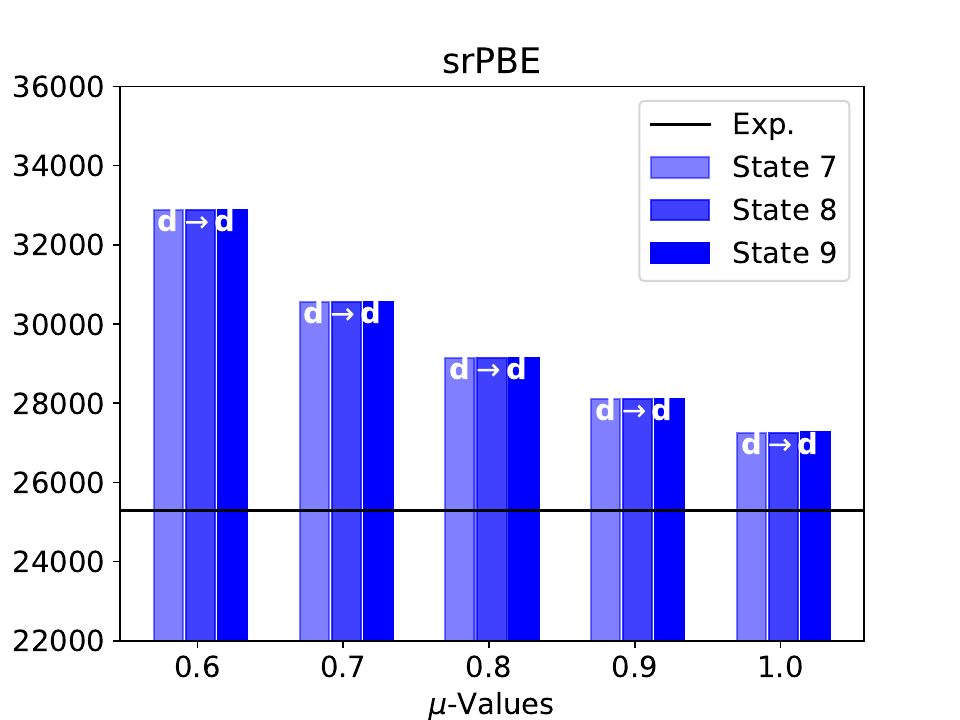}
        \caption{}
        \label{fig:3_srPBE}
    \end{subfigure}
    \caption{Excitation energies for \ce{[Ni(H2O)6]^{2+}} in cm$^{-1}$ for the second  $^3\text{A}_{2\text{g}}\rightarrow\, ^3 \text{T}_{2\text{g}}$ ($t^{6}_{2g}e^{2}_{g}\rightarrow t^{4}_{2g}e^{4}_{g}$) multiplet calculated with cc-pVDZ and srLDA (a) or srPBE (b).}
    \label{fig:mu_invistation_3}
\end{figure}

Finally, we also investigated the $\mu$-dependence on the three transitions in Table \ref{srDFTtable}. Different recommendations for this value exist in the literature.
Analysis of ground-state energies\cite{fromager2007universality} and excitation energies of medium sized organic molecules\cite{Hubert2016a,Hubert2016b} suggested a value of $\mu = 0.4$ to be optimal.
However, later investigations have also suggested that a higher degree of the multiconfigurational wave functions is required for transition metal complexes and it has been suggested to use $\mu=1.0$.\cite{kjellgren2021}
We  were not able to converge the MC-srDFT wave function with $\mu$-values below 0.6 (see Section \ref{Comp}), since the second-order algorithm struggles with numerical noise, when the active space occupation numbers become very close to 2 or 0.  
Our investigated  interval is therefore $\mu = 0.6$ to $\mu=1.0$. 

Results for the individual transitions obtained with different $\mu$-values are given in Figs.~\ref{fig:mu_invistation_1}-\ref{fig:mu_invistation_3}.
Since we only show vacuum results while  the experiment is obtained in aqueous solvent, the  solvent may influence our results: a TD-DFT investigation for the first two-excitations estimated this effect to be an increase of around 500--600 cm$^{-1}$ to the excitation energies.\cite{Radon2018}

For the first two transitions in Figs.~\ref{fig:mu_invistation_1} and \ref{fig:mu_invistation_2}, the $\mu$-dependence is close to negligible for both functionals, and srPBE generally overestimates the excitation energies as discussed above. 
This is very satisfactory, ideally we would have a weak $\mu$-dependence, i.e. the results are not sensitive to the used $\mu$-value.
Interestingly, srLDA performs better, which is an observation also seen for singlet-triplet excitations and linear response properties with MC-srDFT.\cite{kjellgren2019triplet} 

The double-excitation (second $^3\text{A}_{2\text{g}}\rightarrow\, ^3 \text{T}_{2\text{g}}$ multiplet) in Fig.~\ref{fig:mu_invistation_3}, shows slightly more dependence on the $\mu$-value.
Still, over the entire interval, both srLDA and srPBE perform far better than regular KS-DFT and always obtain the correct (doubly excited) transition. 
For both functionals, increasing $\mu$-value lowers the excitation energy.
Since srPBE generally overestimates, this leads to improved agreement with experiment for higher $\mu$-values, whereas it is opposite for srLDA, which already slightly underestimates the excitation energy at  $\mu=0.6$.
We cannot, at this point, give a general recommendation for the optimal $\mu$-value, but clearly this should be investigated with a larger number of transition metal complexes.
These studies should also include functionals with the on-top pair density, and we are working in these directions.
The results do indicate that the higher $\mu$-values give a better description of the configurations in excitations with double-excitation character.

\section{Conclusions}\label{Conclusion}

We have derived the underlying theory and implemented a linear response version of the MC-srDFT method for open-shell molecular systems. This can also be viewed as a generalization of TD-DFT to non-singlet multiconfigurational wave functions. Our first calculations showcase the method for the UV-vis spectrum of a simple transition metal complex,  \ce{[Ni(H2O)6]^{2+}}. The transitions in this spectrum are of $d$-$d$ type and \ce{[Ni(H2O)6]^{2+}} is chosen since it is known that TD-DFT will fail for at least one of the peaks in the experimental spectrum, which is a double excitation -- a known weakness of traditional TD-DFT. As expected, TD-DFT indeed fails for this peak, and we show how our generalization, TD-MC-srDFT, succeeds.

The TD-MC-srDFT method currently only includes the spin density in the exchange-correlation functional. However, the method can be extended to other functionals, e.g., based on the on-top pair-density. Such work is currently being pursued in our groups.  

The open-shell MC-srDFT singlet linear response method presented here was implemented in a local version of the Dalton program\cite{aidas2014d}
and will be included in the next public release.

\section{Supplementary Material}

The Supplementary Material contains a study of the $\mu$-dependence:
a comparison of the cc-pVDZ and aug-cc-pVTZ basis sets, showing that the difference is unimportant.
Dalton input files for one of the $\mu$-values can also be found in the supplementary material.

\begin{acknowledgments}
EDH thanks The Villum Foundation, Young Investigator Program (grant no. 29412), the Independent Research Fund Denmark (grant no. 0252-00002B), and the Novo Nordisk Foundation (grant no. NNF26OC0113164) for support. 
\end{acknowledgments}

\bibliographystyle{unsrtnat}
\bibliography{references.bib}

\end{document}

\hspace{1cm}
\author{Frederik Kamper Jørgensen}
\affiliation{Department of Physics, Chemistry and Pharmacy, University of Southern Denmark, Campusvej~55, DK--5230 Odense M, Denmark}

\author{Hans Jørgen Aagaard Jensen}
\affiliation{Department of Physics, Chemistry and Pharmacy, University of Southern Denmark, Campusvej~55, DK--5230 Odense M, Denmark}

\author{Erik Donovan Hedegård}
\affiliation{Department of Physics, Chemistry and Pharmacy, University of Southern Denmark, Campusvej~55, DK--5230 Odense M, Denmark}
\email{erdh@sdu.dk}

\date{\today}

\title{Supplemental Material: Linear response theory for open-shell systems with multiconfigurational
short-range density functional theory \newline} 

\maketitle

\tableofcontents

\newpage

\section{Study of different $\mu$-values for srLDA and srPBEgws}

The experimental numbers are from Chr. Klixbüll Jørgensen.\cite{jorgensen1954,jorgensen1955}
The measurements of \ce{[Ni(H2O)6]^{2+}} were performed in 0.5 M \ce{Ni(NO3)2} in \ce{H2O}.

\begin{table}[htb!]
\caption{Excitation energies for \ce{[Ni(H2O)6]^{2+}} in cm$^{-1}$ calculated with cc-pVDZ and $\mu=0.6$.}
	\begin{tabular*}{\linewidth}{@{\extracolsep{\fill}}ccclc} 
		\hline
		\hline
	Transition       &  srLDA  & srPBE  &  Assignment        & Experiment\cite{jorgensen1954,jorgensen1955} \\
	\hline
    1                &  9075   &    11417.          &                                                              & 8500           \\
    2                &  9079   &    11421.          &  $t^{6}_{2g}e^{2}_{g}\rightarrow t^{5}_{2g}e^{3}_{g}$ (d-d)  & 8500           \\
    3                &  9084   &    11426.          &                                                              & 8500           \\
    \hline
    4                &  14281  &   17716            &                                                              & 13500          \\
    5                &  14289  &   17725            &  $t^{6}_{2g}e^{2}_{g}\rightarrow t^{5}_{2g}e^{3}_{g}$  (d-d) & 13500          \\
    6                &  14294  &   17730            &                                                              & 13500          \\
    \hline
    7                &   23054 &  32874             &                                                              &  25300         \\
    8                &   23057 &  32878             &  $t^{6}_{2g}e^{2}_{g}\rightarrow t^{4}_{2g}e^{4}_{g}$ (d-d)  &  25300         \\    
    9                &   23066 &  32887             &                                                              &  25300         \\
\hline
\hline
\end{tabular*}
\end{table}

\begin{table}[htb!]
\caption{Excitation energies for \ce{[Ni(H2O)6]^{2+}} in cm$^{-1}$ calculated with cc-pVDZ and $\mu=0.8$.}
	\begin{tabular*}{\linewidth}{@{\extracolsep{\fill}}ccclc} 
		\hline
		\hline
	Transition       &  srLDA  & srPBE      &  Assignment                                                 & Experiment\cite{jorgensen1954,jorgensen1955} \\
	\hline
    1                &   8502  & 10654      &                                                              & 8500           \\
    2                &   8507  & 10658      &  $t^{6}_{2g}e^{2}_{g}\rightarrow t^{5}_{2g}e^{3}_{g}$ (d-d)  & 8500           \\
    3                &   8511  &  10662     &                                                              & 8500           \\
    \hline
    4                &   14303 &  17454     &                                                              & 13500          \\
    5                &   14311 &  17462     &  $t^{6}_{2g}e^{2}_{g}\rightarrow t^{5}_{2g}e^{3}_{g}$  (d-d) & 13500          \\
    6                &   14316 &  17468     &                                                              & 13500          \\
    \hline
    7                &   20416 &  29144     &                                                              &  25300         \\
    8                &   20419 &  29152     &  $t^{6}_{2g}e^{2}_{g}\rightarrow t^{4}_{2g}e^{4}_{g}$ (d-d)  &  25300         \\    
    9                &   20425 &  29152     &                                                              &  25300         \\
\hline
\hline
\end{tabular*}
\end{table}

\begin{table}[htb!]
\caption{Excitation energies for \ce{[Ni(H2O)6]^{2+}} in cm$^{-1}$ calculated with cc-pVDZ and $\mu=0.9$.}
	\begin{tabular*}{\linewidth}{@{\extracolsep{\fill}}ccclc} 
		\hline
		\hline
	Transition       &  srLDA  & srPBE    &  Assignment                                                 & Experiment\cite{jorgensen1954,jorgensen1955} \\
	\hline
    1                &   8277  &  10310   &                                                              & 8500           \\
    2                &   8281  &  10315   &  $t^{6}_{2g}e^{2}_{g}\rightarrow t^{5}_{2g}e^{3}_{g}$ (d-d)  & 8500           \\
    3                &   8285  &  10319   &                                                              & 8500           \\
    \hline
    4                &   14375 &  17389  &                                                              & 13500          \\
    5                &   14383 &  17397  &  $t^{6}_{2g}e^{2}_{g}\rightarrow t^{5}_{2g}e^{3}_{g}$  (d-d) & 13500          \\
    6                &   14388 &  17402  &                                                              & 13500          \\
    \hline
    7                &   19952 &  28105  &                                                              &  25300         \\
    8                &   19955 &  28108  &  $t^{6}_{2g}e^{2}_{g}\rightarrow t^{4}_{2g}e^{4}_{g}$ (d-d)       &  25300         \\    
    9                &   19960 &  28113  &                                                              &  25300         \\
\hline
\hline
\end{tabular*}
\end{table}

\begin{table}[htb!]
\caption{Excitation energies for \ce{[Ni(H2O)6]^{2+}} in cm$^{-1}$ calculated with cc-pVDZ and $\mu=1.0$.}
	\begin{tabular*}{\linewidth}{@{\extracolsep{\fill}}ccclc} 
		\hline
		\hline
	Transition       &  srLDA  & srPBE    &  Assignment                                                 & Experiment\cite{jorgensen1954,jorgensen1955} \\
	\hline
    1                &   8088  &   9994   &                                                              & 8500           \\
    2                &   8092  &   9998   &  $t^{6}_{2g}e^{2}_{g}\rightarrow t^{5}_{2g}e^{3}_{g}$ (d-d)  & 8500           \\
    3                &   8096  &   10002  &                                                              & 8500           \\
    \hline
    4                &   14452 &   17348  &                                                              & 13500          \\
    5                &   14459 &   17355  &  $t^{6}_{2g}e^{2}_{g}\rightarrow t^{5}_{2g}e^{3}_{g}$  (d-d) & 13500          \\
    6                &   14464 &   17360  &                                                              & 13500          \\
    \hline
    7                &   19730 &   27256  &                                                              &  25300         \\
    8                &   19733 &   27258  &  $t^{6}_{2g}e^{2}_{g}\rightarrow t^{4}_{2g}e^{4}_{g}$ (d-d)  &  25300         \\    
    9                &   19736 &   27263  &                                                              &  25300         \\
\hline
\hline
\end{tabular*}
\end{table}

\clearpage
\section{Comparison of cc-pVDZ and aug-cc-pVTZ for srPBEGWS}

\begin{table}[htb!]
\caption{Excitation energies for \ce{[Ni(H2O)6]^{2+}} in cm$^{-1}$ calculated with cc-pVDZ (DZ) and aug-cc-pVTZ (aTZ) and $\mu=1.0$.}
	\begin{tabular*}{\linewidth}{@{\extracolsep{\fill}}ccclc} 
		\hline
		\hline
	Transition       &   srPBE (DZ)  & srPBE  (aTZ)  &  Assignment                                                 & Experiment\cite{jorgensen1954,jorgensen1955} \\
	\hline
    1                &   9994  & 10105  &                                                              & 8500           \\
    2                &   9998  & 10109  &  $t^{6}_{2g}e^{2}_{g}\rightarrow t^{5}_{2g}e^{3}_{g}$ (d-d)  & 8500           \\
    3                &   10002 & 10113  &                                                              & 8500           \\
    \hline
    4                &  17348  & 17315  &                                                              & 13500          \\
    5                &  17355  & 17322  &  $t^{6}_{2g}e^{2}_{g}\rightarrow t^{5}_{2g}e^{3}_{g}$  (d-d) & 13500          \\
    6                &  17360  & 17328  &                                                              & 13500          \\
    \hline
    7                &  27256  & 27519  &                                                              &  25300         \\
    8                &  27258  & 27521  &  $t^{6}_{2g}e^{2}_{g}\rightarrow t^{4}_{2g}e^{4}_{g}$ (d-d)  &  25300         \\    
    9                &  27263  & 27525  &                                                              &  25300         \\
\hline
\hline
\end{tabular*}
\end{table}

\clearpage

\section{Dalton input files for \ce{[Ni(H2O)6]^{2+}} }

\subsection{The .dal input file -- wave function and response calculations}

\begin{verbatim}
**DALTON INPUT
.FCKTRA
.DIRECT
.RUN WAVE FUNCTION
**WAVE FUNCTIONS
.RESTART
.MCSRDFT
.SRFUN
SRXPBEGWS SRCPBEGWS
.ERF
1.0
*OPTIMIZATION
.THRESH
1.D-06
*CONFIGURATION INPUT
.INACTIVE
39
.CAS SPACE
10
.ELECTRONS
8
.SPIN MULT
3
**END OF DALTON INPUT
\end{verbatim}

\begin{verbatim}
**DALTON INPUT
.FCKTRA
.DIRECT
.RUN RESPONSE
**WAVE FUNCTIONS
.RESTART
.MCSRDFT
.SRFUN
SRXPBEGWS SRCPBEGWS
.ERF
1.0
*OPTIMIZATION
.THRESH
1.D-06
*CONFIGURATION INPUT
.INACTIVE
39
.CAS SPACE
10
.ELECTRONS
8
.SPIN MULT
3
**RESPONSE
.TDA
.MAXRM
2000
.MAXPHP
0
*LINEAR
.MAX IT
200
.DIPLEN
.SINGLE RESIDUES
.ROOTS
21
.NSTART
30
.THCLR
5.0D-4
**END OF DALTON
\end{verbatim}

\subsection{The .mol input file}

\begin{verbatim}
BASIS
cc-pVDZ


AtomTypes=3 Charge=2 NoSymmetry Angstrom
Atoms=1 Charge=28
Ni  -1.67964392677227     -0.63797456845897     14.06457544755281
Atoms=6 Charge=8
O   -2.10958294266048     -2.55734349210306     13.37018192686174
O    0.11646036689417     -0.65907702611550     13.00357098810389
O   -1.24978564101432      1.28151002123175     14.75904994383414
O   -2.65056414940212      0.17642191934110     12.40684498994442
O   -3.47578756004624     -0.61670096271227     15.12557646841823
O   -0.70883191847866     -1.45263750587625     15.72222731804265
Atoms=12 Charge=1
H   -2.59526536155754     -2.77198862507542     12.56193780889538
H   -1.86345331698591     -3.38682371708082     13.80211862458841
H    0.76603344234761      0.05661943355557     12.97138706144771
H    0.43990725593628     -1.38334556990549     12.45036421227273
H   -1.49615450315283      2.11098173635676     14.32723026515739
H   -0.76374308385539      1.49623039600942     15.56705818959900
H   -3.58766792003190      0.40988356135387     12.35617976131586
H   -2.24067303820272      0.39324262293882     11.55824006106865
H   -3.79904775784907      0.10754957927237     15.67891487169462
H   -4.12545902775248     -1.33230816116099     15.15777345780777
H   -1.11871346679809     -1.66896919536972     16.57096082217635
H    0.22827254938197     -1.68607044620116     15.77300778121817
\end{verbatim}

\clearpage

\bibliographystyle{unsrtnat}
\bibliography{references.bib}